\documentclass[10pt,aps,prl,twocolumn,preprintnumbers,nofootinbib]{revtex4-2}
\usepackage{amsmath,amssymb,mathtools}
\usepackage{graphicx}
\usepackage{xspace}
\usepackage{hyperref}
\hypersetup{hidelinks}
\newcommand{\dd}{\mathrm{d}}
\newcommand{\GeV}{\mathrm{GeV}}
\newcommand{\TeV}{\mathrm{TeV}}
\newcommand{\NNLOJET}{\textsc{NNLOjet}\xspace}
\newcommand{\pine}{\texttt{PineAPPL}\xspace}
\newcommand{\PDF}{\texttt{PDF4LHC21}\xspace}
\newcommand{\code}[1]{\texttt{#1}}
\newcommand{\NPCpi}{\code{NPC23-Pi}\xspace}
\newcommand{\NNFFpi}{\code{NNFF-Pi}\xspace}
\newcommand{\MAPpi}{\code{MAP-Pi}\xspace}
\newcommand{\BDSSVpi}{\code{BDSSV-Pi}\xspace}
\newcommand{\HAPSpi}{\code{HAPS-Pi}\xspace}
\newcommand{\NPCka}{\code{NPC23-Ka}\xspace}
\newcommand{\NNFFka}{\code{NNFF-Ka}\xspace}
\newcommand{\MAPka}{\code{MAP-Ka}\xspace}
\newcommand{\HAPSka}{\code{HAPS-Ka}\xspace}

\begin{document}

\preprint{ZU-TH 55/26}

\title{\boldmath Higher-order QCD Predictions for \texorpdfstring{$Z$}{Z}-tagged Hadron-in-Jet Production at the LHC}

\author{Gabriele Fiore$^a$, Aude Gehrmann--De Ridder$^{a,b}$, Alexander Huss$^{c}$,\\ Francesco Merlotti$^a$, Giovanni Stagnitto$^d$}
\affiliation{$^a$ Institute for Theoretical Physics, ETH, CH-8093 Z\"urich, Switzerland\\
             $^b$ Physik-Institut, Universit\"at Z\"urich, Winterthurerstrasse 190, 8057 Z\"urich, Switzerland\\
             $^c$ Institut für Theoretische Physik und Astrophysik, Universit\"at W\"urzburg, Emil-Hilb-Weg 22, 97074 W\"urzburg, Germany\\
             $^d$ Universit\`{a} di Genova \& INFN, Via Dodecaneso 33, I-16146 Genova, Italy}

\begin{abstract}
Identified hadrons in jets recoiling against a $Z$ boson at the LHC probe fragmentation in kinematics complementary to $e^+e^-$ annihilation and semi-inclusive deep-inelastic scattering. We present the first next-to-next-to-leading order (NNLO) QCD predictions for this process and compare them with LHCb data for identified charged pions and kaons at $\sqrt{s}=13\,\TeV$, using interpolation grids to quickly evaluate several fragmentation function (FF) sets and their uncertainties. The strong dependence of the predictions on the FF set, especially for kaons, makes these data valuable for global NNLO FF fits.
\end{abstract}

\maketitle

\textit{Introduction---}\ignorespaces
Leptonically decaying $Z$ bosons provide a clean experimental signature at colliders, and the accompanying hadronic radiation offers access to parton fragmentation, both semi-inclusively and through hadrons identified inside reconstructed jets~\cite{CMS:2022Zhad,LHCb:2022rky}.
In heavy-ion collisions, the tagged $Z$ boson provides a reference for studying how the quark--gluon plasma modifies the recoiling hadronic system~\cite{CMS:2022Zhad}.
Precise predictions for proton--proton collisions help us understand hadron formation in vacuum and establish a baseline for heavy-ion measurements.

The perturbative description of $Z$ boson production with recoiling QCD radiation has reached a high level of accuracy over the past decade.
Fully differential next-to-next-to-leading order (NNLO) QCD predictions for $Z$+jet production are already available~\cite{Gehrmann-DeRidder:2015wbt,Boughezal:2015ded}.
The identification of hadrons in the final state introduces an additional non-perturbative ingredient, the fragmentation function (FF), which describes the transition of a parton to the observed hadron.
FFs are routinely determined from single-inclusive $e^+e^-$ annihilation (SIA), semi-inclusive deep-inelastic scattering (SIDIS), and hadron-collider data.
Global analyses at next-to-leading order (NLO) combine information from all three processes~\cite{Bertone:2018ecm,Borsa:2023zxk,Gao:2024dbv}.
The first NNLO fits relied on SIA data alone~\cite{Anderle:2015lqa,Bertone:2017tyb,Abdolmaleki:2021yjf}.
Subsequent fits incorporated SIDIS measurements~\cite{Borsa:2022vvp,AbdulKhalek:2022laj,Gao:2025hlm,Soleymaninia:2026edd}, initially with approximate NNLO corrections~\cite{Borsa:2022vvp,AbdulKhalek:2022laj} and later with complete coefficient functions~\cite{Gao:2025hlm}.

At hadron colliders, NNLO QCD predictions are available for single-inclusive identified hadron production~\cite{Czakon:2025yti} and, more recently, for photon-associated semi-inclusive and in-jet hadron production~\cite{Fiore:2026pot}.
For hadrons inside $Z$-tagged jets, NLO predictions are available both at fixed order~\cite{Caletti:2024xaw} and with resummation of $Z$--jet recoil and jet-radius logarithms~\cite{Kang:2019ahe}.
Related projected energy correlators in vector-boson-tagged events, defined without a jet algorithm, have been calculated at NLO+NNLL accuracy~\cite{Generet:2026vto}.
Hadron-collider measurements probe the same FFs as SIA and SIDIS through different flavour combinations and kinematics, providing additional constraints, particularly on the gluon FF~\cite{Bertone:2018ecm}.

In this Letter, we consider the hadron-in-jet production process
\begin{equation}\label{eq:proc}
  pp\to Z(\to\ell^+\ell^-)+j(h)+X\,,
\end{equation}
where the $Z$ boson decays into a charged-lepton pair, and $j(h)$ denotes a jet containing the identified hadron $h$.
We compare our predictions with the LHCb measurement of identified charged pions and kaons in $Z$-tagged jets~\cite{LHCb:2022rky}.
The separate pion and kaon measurements allow us to test different NNLO FF sets and their uncertainties.
None of these fits includes hadron-collider data, and the LHCb measurements access fragmentation in kinematic regimes complementary to those probed in SIA and SIDIS.
We present the first NNLO QCD predictions for this process, and we aim to determine the impact of the NNLO corrections to the pion- and kaon-in-jet distributions and their dependence on the FF input.

\textit{Methodology---}\ignorespaces
The fully differential cross section for the process in Eq.~\eqref{eq:proc} reads
\begin{align}\label{eq:xs}
	\dd\sigma^{Z+j(h)}= \sum_{i,j,p}& \int \dd x_1\dd x_2\dd z\, \mathcal L_{ij}(x_1,x_2,\mu_f^2)\,D_p^h(z,\mu_a^2) \nonumber\\[-2mm]
	& \times\dd\hat\sigma_{ij,p}(x_1,x_2,z;\mu_r^2,\mu_f^2,\mu_a^2)\,,
\end{align}
where the incoming parton luminosity $\mathcal L_{ij}$ is constructed from the parton distribution functions (PDFs).
In the collinear approximation, the FF $D_p^h$ describes the fragmentation of a parton $p$ into a hadron $h$, which carries a fraction $z$ of the parton momentum.
The renormalisation, initial-state factorisation and fragmentation scales are denoted by $\mu_r$, $\mu_f$ and $\mu_a$, respectively.

To cancel the infrared singularities of real and virtual radiation, we employ the \emph{antenna subtraction method}~\cite{Gehrmann-DeRidder:2005btv,Daleo:2006xa,Currie:2013vh}, including its extension to identified final-state hadrons~\cite{Gehrmann:2022cih,Gehrmann:2022pzd,Bonino:2024adk}, which yields finite remainders suitable for numerical integration.
The computation is performed within the parton-level event generator \NNLOJET~\cite{NNLOJET:2025rno}, building on the existing NLO $Z$-associated~\cite{Caletti:2024xaw} and the NNLO photon-associated~\cite{Fiore:2026pot} hadron production calculations.

We characterise the identified hadron by its momentum fraction with respect to the jet $j$ containing it,
\begin{equation}\label{eq:lhcbobs}
  z^h = \frac{\boldsymbol p^h \cdot \boldsymbol p^{j}}{ |\boldsymbol p^{j}|^2}\,,
\end{equation}
which coincides with $z$ at leading order (LO).
With any jet and lepton selections imposed, the momentum sum rule relates the $z^h$-weighted hadron distribution, integrated over the full hadron momentum range, to the $Z$+jet cross section $\sigma^{Z+j}$,
\begin{equation}\label{eq:benchmark}
	\sum_h \int \dd z^h\, z^h\, \frac{\dd\sigma^{Z+j(h)}}{\dd z^h} = \sigma^{Z+j}\,.
\end{equation}
Equation~\eqref{eq:benchmark} holds at each perturbative order and for any $\mu_a$.
We use Eq.~\eqref{eq:benchmark} to validate our $Z+j(h)$ calculation at LO, NLO and NNLO, with a single-hadron toy FF set satisfying the momentum sum rule.
At each order, we find agreement with the existing $Z$+jet calculation~\cite{Gehrmann-DeRidder:2015wbt} within numerical uncertainties.

\textit{Comparison with LHCb data---}\ignorespaces
The LHCb Collaboration measured identified charged hadrons in $Z$-tagged jets at $\sqrt{s} = 13\,\TeV$~\cite{LHCb:2022rky}.
Jets are clustered with the anti-$k_t$ algorithm~\cite{Cacciari:2008gp} with radius parameter $R=0.5$.
$Z$ bosons are reconstructed in the dimuon channel with $m_{\mu\mu} \in [60,120]\,\GeV$, and each muon must satisfy $p_T^\mu>20\,\GeV$ and $\eta^\mu \in [2.0,4.5]$.
The leading jet $j_1$ must satisfy $p_T^{j_1}\in[20,100]\,\GeV$, $\eta^{j_1} \in [2.5,4.0]$, $\Delta\varphi^{Z j_1} > 7\pi/8$, and $\Delta R^{\mu j_1}>0.5$ for each muon.
Selected charged hadrons must be constituents of the leading jet and satisfy $\Delta R^{h j_1} < 0.5$, $|\boldsymbol p^h| >4\,\GeV$, and $p_T^h > 0.25\,\GeV$.

Here we focus on charged pions and kaons.
For both species, the measurements are differential in the hadron-in-jet variable $z^h$ defined in Eq.~\eqref{eq:lhcbobs}, with $j=j_1$.
The data are presented in three intervals of the leading-jet transverse momentum, $p_T^{j_1}\in[20,30]$, $[30,50]$ and $[50,100]\,\GeV$, and in each interval the distributions are normalised to the cross section $\sigma^{Z+j}$ of the selected $Z$+jet events.
The distributions considered are
\begin{equation}\label{eq:distribution_def}
	\frac{\dd \mathcal{R}^{Z+j(h)}}{\dd z^h} \equiv \frac{1}{\sigma^{Z+j}}\frac{\dd \sigma^{Z+j(h)}}{\dd z^{h}}\,.
\end{equation}

We define the electroweak couplings in the $G_\mu$ scheme, with $G_F=1.1663787\times10^{-5}\,\GeV^{-2}$, $M_Z = 91.1876\,\GeV$, $\Gamma_Z = 2.4952\,\GeV$, $M_W = 80.379\,\GeV$, and $\Gamma_W = 2.085\,\GeV$.

We employ the central member of the NNLO PDF set \PDF~\cite{PDF4LHCWorkingGroup:2022cjn} at every perturbative order.
The strong coupling, with reference value $\alpha_s(M_Z) = 0.118$, and its evolution are supplied by the same PDF set through LHAPDF6~\cite{Buckley:2014ana}.

We expand the normalised distribution in Eq.~\eqref{eq:distribution_def} consistently in powers of the renormalised coupling $\alpha_s$ and truncate it at the respective order.
As central renormalisation and factorisation scales, we choose the transverse energy of the $Z$ boson,
\begin{equation}\label{eq:scales}
  \mu_r = \mu_f = E_T^Z = \sqrt{m_{\mu\mu}^2+\left(p_T^Z\right)^2}\,,
\end{equation}
where $m_{\mu\mu}$ and $p_T^Z$ are the invariant mass and transverse momentum of the dimuon system, respectively.
In the massless limit, this scale reduces to the transverse momentum of the boson, as in photon-associated hadron production~\cite{Fiore:2026pot}.
The same choice was also adopted in NNLO predictions for $Z$+jet production~\cite{GehrmannDeRidder:2016Zpt,Gauld:2023zlv}.
For the fragmentation scale, we adopt the in-jet choice $\mu_a = R \cdot p_T^{j_1}$, as advocated in~\cite{Caletti:2024xaw,Fiore:2026pot}.

\begin{figure*}[!t]
  \centering
  \includegraphics[width=\textwidth]{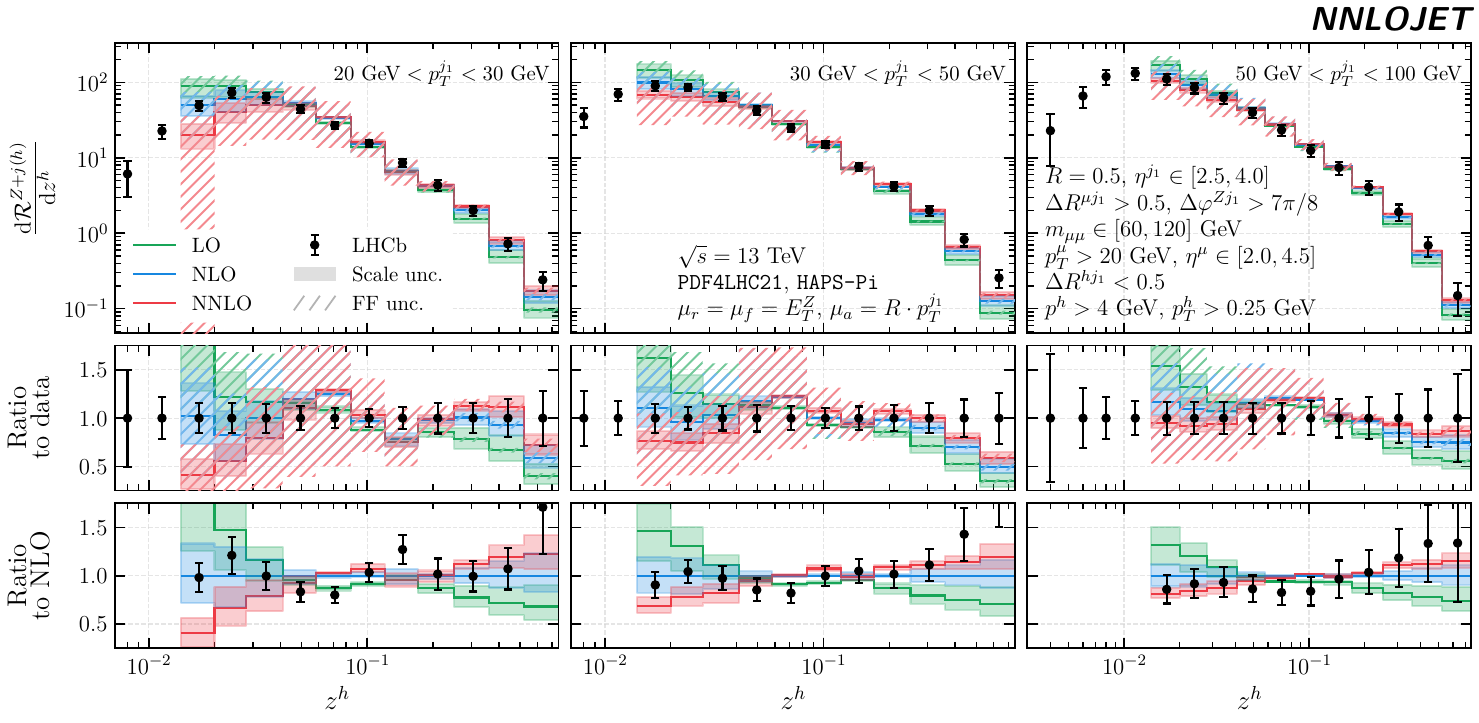}
  \caption{LHCb data~\cite{LHCb:2022rky} and \HAPSpi predictions through NNLO for the charged-pion $z^h$ distribution in $Z$-tagged jets for $p_T^{j_1} \in [20,30]\,\GeV$ (left), $p_T^{j_1}\in[30,50]\,\GeV$ (centre) and $p_T^{j_1}\in[50,100]\,\GeV$ (right).
  The middle and lower panels show the ratios of the predictions to the data and to the NLO prediction, respectively.
  Shaded bands show scale uncertainties and hatched bands show FF uncertainties.}
  \label{fig:pion}
\end{figure*}

We use interpolation grids to evaluate the predictions rapidly for different FF sets and their error members.
The reported FF uncertainties in this Letter correspond to 68\% confidence intervals, computed according to the prescription of each set.
To reduce the grid size while retaining the full FF dependence, we integrate over the incoming parton momentum fractions $x_1$ and $x_2$ with the \PDF set and compute the PDF-folded cross sections
\begin{align}
	\label{eq:pdf-folded}
	\dd \tilde\sigma_p(z;\mu_r^2,\mu_a^2) = \sum_{ij} & \int \dd x_1 \dd x_2\, \mathcal{L}_{ij}(x_1,x_2,\mu_f^2) \nonumber \\[-2mm]
	& \times \dd \hat\sigma_{ij,p}(x_1,x_2,z;\mu_r^2,\mu_f^2,\mu^2_a)\,.
\end{align}
Inserting this definition into Eq.~\eqref{eq:xs} reduces it to a single convolution with the FFs,
\begin{equation}
	\dd\sigma^{Z+j(h)}=\sum_p\int\dd z\,D_p^h(z,\mu_a^2)\,\dd\tilde\sigma_p(z;\mu_r^2,\mu_a^2)\,.
\end{equation}
We store the PDF-folded cross sections in \pine grids~\cite{Jezo:2026adf} using a private interface to the \NNLOJET infrastructure.
The grid predictions are validated against direct \NNLOJET calculations.

Folding the parton luminosity into the grids fixes $\mu_f$ at $E_T^Z$.
We therefore estimate the uncertainty from missing higher orders using the bin-by-bin envelope of the seven-point variation of $(\mu_r,\mu_a)$, applied to the expanded ratio of Eq.~\eqref{eq:distribution_def}.
We checked with direct \NNLOJET calculations that the effect of varying $\mu_f$ is small compared with the fragmentation-scale and FF uncertainties.

\textit{Charged pions---}\ignorespaces
For charged pions we use the NNLO FF sets \NPCpi~\cite{Gao:2025hlm}, \NNFFpi~\cite{Bertone:2017tyb}, \HAPSpi~\cite{Soleymaninia:2026edd}, \BDSSVpi~\cite{Borsa:2022vvp}, and \MAPpi~\cite{AbdulKhalek:2022laj}.
The \NNFFpi set is extracted solely from SIA data, while the others include both SIA and SIDIS measurements in their fits; of these, \BDSSVpi, \HAPSpi and \MAPpi employ approximate NNLO SIDIS coefficient functions.
We recall that none of the selected FF sets includes hadron-collider data.

Figure~\ref{fig:pion} compares the LHCb charged-pion distributions with \HAPSpi predictions through NNLO.
The NLO corrections substantially reshape the LO spectrum and improve agreement with the data at both small and large $z^h$.
\begin{figure}[!htb]
	\centering
	\includegraphics[width=\columnwidth]{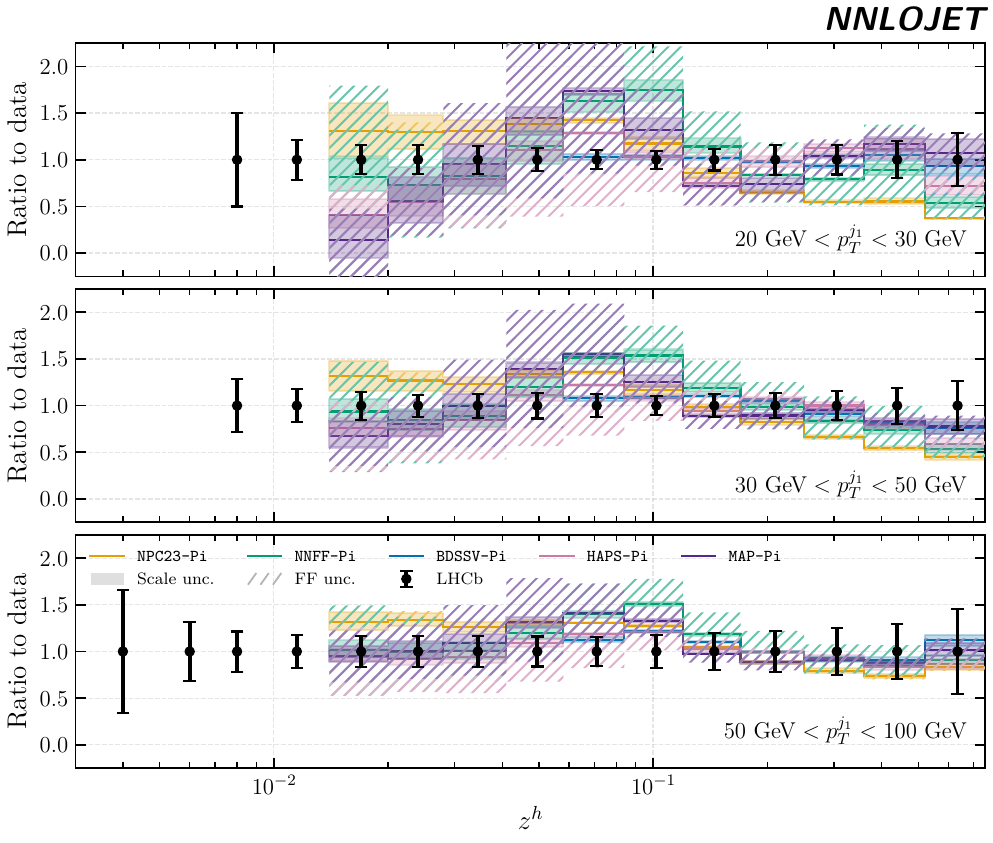}
	\caption{Ratio to the LHCb data~\cite{LHCb:2022rky} of the NNLO predictions for charged pions obtained with \NPCpi, \NNFFpi, \BDSSVpi, \HAPSpi and \MAPpi, for $p_T^{j_1} \in [20,30]\,\GeV$ (top), $p_T^{j_1} \in [30,50]\,\GeV$ (middle), and $p_T^{j_1}\in[50,100]\,\GeV$ (bottom).
	Shaded bands show scale uncertainties and hatched bands show FF uncertainties.}
	\label{fig:ffsets-pi}
\end{figure}
\begin{figure*}[!t]
	\centering
	\includegraphics[width=\textwidth]{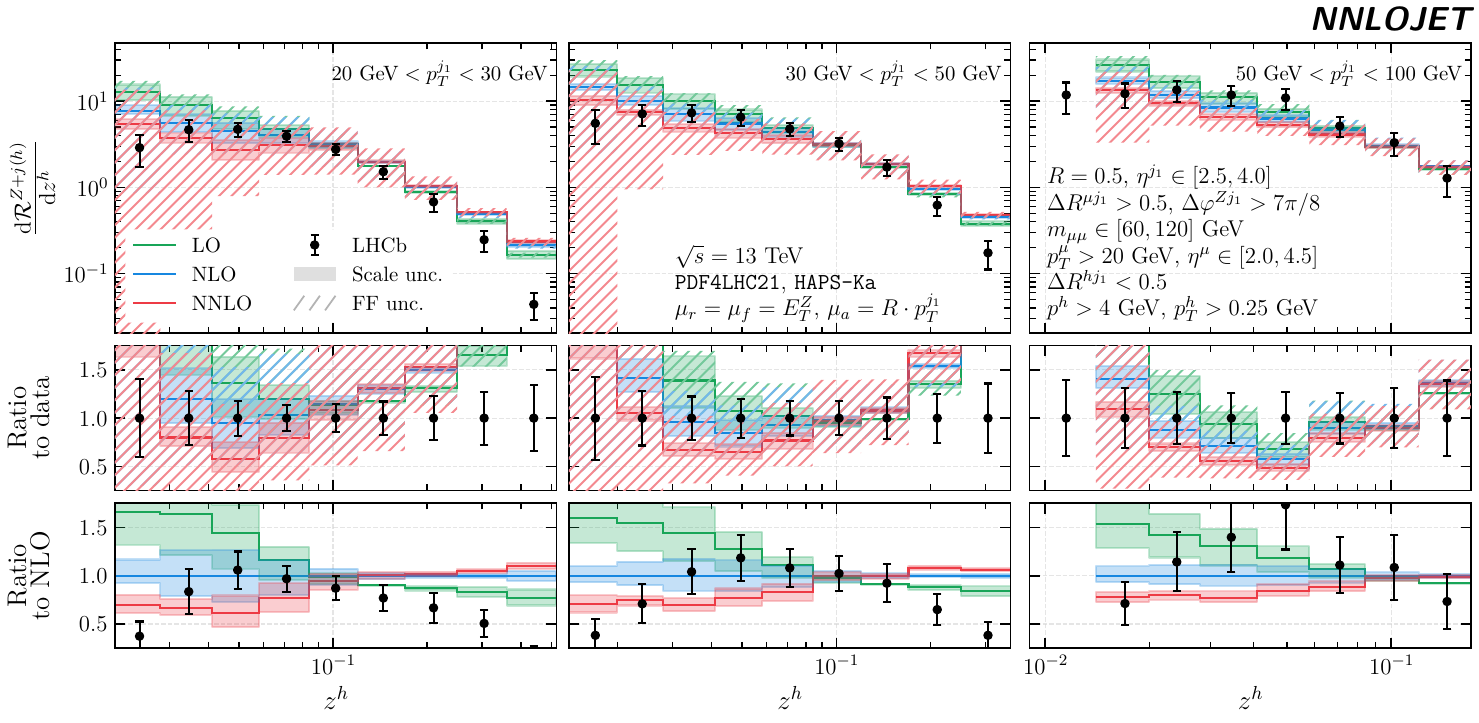}
  \caption{LHCb data~\cite{LHCb:2022rky} and \HAPSka predictions through NNLO for the charged-kaon $z^h$ distribution in $Z$-tagged jets for $p_T^{j_1} \in [20,30]\,\GeV$ (left), $p_T^{j_1}\in[30,50]\,\GeV$ (centre) and $p_T^{j_1}\in[50,100]\,\GeV$ (right).
  The middle and lower panels show the ratios of the predictions to the data and to the NLO prediction, respectively.
  Shaded bands show scale uncertainties and hatched bands show FF uncertainties.}
	\label{fig:kaon}
\end{figure*}
For $z^h \gtrsim 0.05$, the NNLO corrections are small and the NNLO predictions lie close to the NLO band. At smaller $z^h$, the corrections become large and negative.
Convergence improves as the leading-jet $p_T$ increases.
For $z^h \lesssim 0.1$, the \HAPSpi FF uncertainties exceed the scale uncertainties.

In Fig.~\ref{fig:ffsets-pi} we compare NNLO predictions obtained with the five selected charged-pion FF sets.\footnote{Using the LO relation $z^h=z$, we display only bins that lie entirely within each FF set's tabulated $z$ range. For \BDSSVpi, the range starts at $z=0.05$, so the first complete bin begins at $z^h=0.058$. For \NPCpi, \NNFFpi and \HAPSpi, the corresponding limits are $z=0.01$ and $z^h=0.014$. The first displayed \MAPpi bin also begins at $z^h=0.014$.}
The spread among the predictions exceeds the scale uncertainties and, over most of the measured range, also the experimental uncertainties. In several bins the FF uncertainty bands of different sets do not overlap, so the uncertainties quoted for the individual sets do not account for the differences among them. Both the spread and the individual FF uncertainties are largest in the lowest $p_T^{j_1}$ interval, and both decrease as $p_T^{j_1}$ increases. This pattern reflects the partonic origin of the observed pions: gluon fragmentation dominates at intermediate $z^h$ in the lowest $p_T^{j_1}$ interval, whereas light-quark fragmentation becomes increasingly important at higher $p_T^{j_1}$. The light-quark FFs are well constrained at intermediate and large $z$, where most SIA and SIDIS data lie~\cite{Gao:2025hlm}. In contrast, SIA and SIDIS data constrain the gluon FF only indirectly, through scaling violations and higher-order coefficient functions~\cite{Bertone:2017tyb,Borsa:2022vvp,Gao:2025hlm,Soleymaninia:2026edd}. Consequently, in the lowest $p_T^{j_1}$ interval the predictions differ even at large $z^h$, where the gluon FF is least constrained and the size of the gluon contribution differs substantially among the sets. At small $z^h$, where few data enter the fits, the spread persists in all intervals. With uncertainties smaller than this spread, the LHCb data can thus constrain the gluon FF, reducing both the spread and the individual uncertainties.
\begin{figure}[!htb]
	\centering
	\includegraphics[width=\columnwidth]{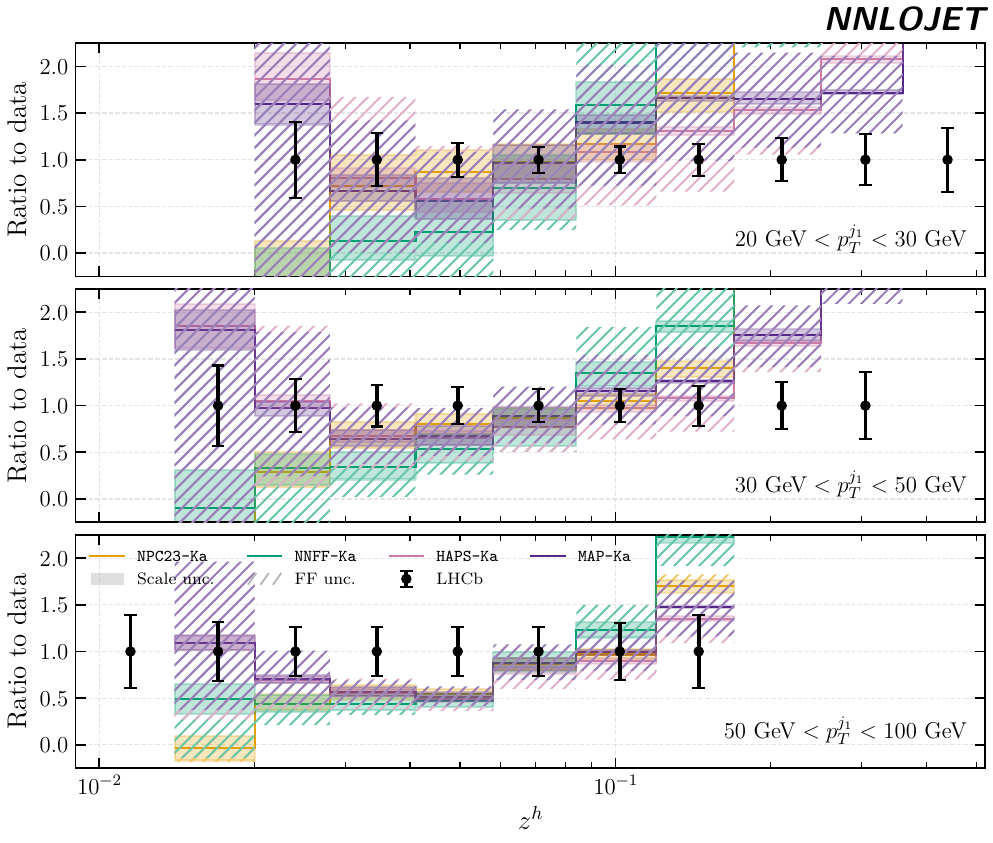}
	\caption{Ratio to the LHCb data~\cite{LHCb:2022rky} of the NNLO predictions for charged kaons obtained with \NPCka, \NNFFka, \HAPSka and \MAPka, for $p_T^{j_1} \in [20,30]\,\GeV$ (top), $p_T^{j_1} \in [30,50]\,\GeV$ (middle), and $p_T^{j_1}\in[50,100]\,\GeV$ (bottom).
	Shaded bands show scale uncertainties and hatched bands show FF uncertainties.}
	\label{fig:ffsets-ka}
\end{figure}

\textit{Charged kaons---}\ignorespaces
For charged kaons, we use the NNLO FF sets \NPCka~\cite{Gao:2025hlm}, \NNFFka~\cite{Bertone:2017tyb}, \HAPSka~\cite{Soleymaninia:2026edd} and \MAPka~\cite{AbdulKhalek:2022laj} from the same analyses as the corresponding pion sets.
For $z^h \gtrsim 0.1$, the \HAPSka distributions in Fig.~\ref{fig:kaon} show a convergence pattern similar to that for pions in Fig.~\ref{fig:pion}. At smaller $z^h$, convergence deteriorates more sharply for kaons.
The \HAPSka predictions describe the data poorly at all three orders, and FF uncertainties dominate throughout the $z^h$ spectrum.

Figure~\ref{fig:ffsets-ka} shows a larger spread among the four NNLO kaon predictions than among the pion predictions in Fig.~\ref{fig:ffsets-pi}.
The central predictions from all four sets exceed the data towards the upper end of each measured $z^h$ range.
The excess sets in around $z^h=0.1$ in all three $p_T^{j_1}$ intervals, although the corresponding kaon momenta differ by roughly a factor of three.
This behaviour is not expected from experimental or hadron-mass effects, which depend on the hadron momentum and would shift the excess to smaller $z^h$ as $p_T^{j_1}$ increases.
Moreover, our \HAPSpi pion predictions, which use the same partonic cross sections, describe the data in the same $z^h$ range.
These observations point to an overestimate of the kaon FFs at large $z$ in current fits to SIA and SIDIS data, suggesting that kaon production in $Z$-tagged jets is lower than these fits predict.
As for pions, kaons in lower-$p_T$ jets originate largely from gluons, making the predictions sensitive to the gluon-to-kaon FF, which SIA and SIDIS constrain only weakly.
At higher jet transverse momenta, light-quark fragmentation gives the largest contribution to kaon production.
At small $z^h$, neglected kaon-mass effects may also reduce the accuracy of the predictions~\cite{Bertone:2017tyb}.

\textit{Conclusions---}\ignorespaces
In this Letter, we present NNLO QCD predictions for identified charged pions and kaons in $Z$-tagged jets, and compare them with the LHCb measurement of the $z^h$ distributions in three intervals of the leading-jet transverse momentum.
We obtain predictions for several NNLO FF sets, including both scale and FF uncertainties, using interpolation grids to evaluate each set and its error members efficiently.
The interface for producing FF grids will be available in a future public release of \NNLOJET, allowing such measurements to be included in global NNLO fits.

For pions, the NNLO corrections are moderate at intermediate and large $z^h$, and perturbative convergence improves as the leading-jet $p_T$ increases.
At small $z^h$, the higher-order corrections grow, and FF uncertainties can exceed the scale uncertainties.
For kaons, the NNLO predictions consistently overestimate the data at large $z^h$, and FF uncertainties typically dominate across the full $z^h$ spectrum.

The spread among FF sets exceeds the scale uncertainties and may reflect weak constraints from SIA and SIDIS data on the gluon FF and, for kaons, on the separation of gluon and light-quark fragmentation.
Therefore, vector-boson-tagged hadron-in-jet measurements provide important complementary information on FFs.
The NNLO calculations presented in this Letter and in our previous work~\cite{Fiore:2026pot} will enable the inclusion of hadron-collider data in future global NNLO FF fits.

\textit{Acknowledgements---}\ignorespaces
We are grateful to Ignacio Borsa and Tanjona Rabemananjara for helpful discussions on the use of \pine grids and the implementation of their interface to the \NNLOJET code.
We thank Thomas Gehrmann and Samu\"el Bakker for constructive discussions and comments to the manuscript.
The work of GF, AG, and FM is supported by the Swiss National Science Foundation (SNF) under contract 200021-231259 and by the Swiss National Supercomputing Centre (CSCS) under project ID ETH5f.
The work of GS is supported by the EU Horizon Europe research and innovation programme under the Marie Sk\l{}odowska-Curie Action HIPFLAPP, grant agreement 101149076.

\bibliography{bibliography}
\end{document}